%% file: main.tex
\documentclass[preprint,aps,prd,showpacs,nofootinbib,superscriptaddress,12pt]{revtex4-1}

\usepackage[a4paper,margin=25mm]{geometry}
\usepackage{amsmath,amssymb,amsfonts,bm,booktabs}
\usepackage{graphicx,slashed,mathrsfs,microtype}
\usepackage[colorlinks=true,allcolors=blue]{hyperref}
\graphicspath{{figures/}{fig/}}
\allowdisplaybreaks[2]
\newcommand{\dd}{\mathrm d}

\begin{document}

\title{NLO corrections to the twist-three quark--gluon--quark TMD correlator $\widetilde f^{\perp(1)}_{F}-i\widetilde g^{\perp(1)}_{F}$: the $x_3>0$ case}

\author{Shu-Ze Chen}
\affiliation{School of Physics, Jiangxi Normal University, Nanchang 330022, China}
\author{An-Ping Chen}
\email{chenanping@jxnu.edu.cn}
\affiliation{School of Physics, Jiangxi Normal University, Nanchang 330022, China}
\affiliation{Jiangxi Provincial Key Laboratory of Advanced Electronic Materials and Devices, Nanchang 330022, China}

\begin{abstract}
We calculate the unpolarized twist-three quark--gluon--quark
transverse-momentum-dependent (TMD) correlator for a massless quark
target through $O(\alpha_s^2)$,
retaining both momentum fractions in the region $x_3=x_1+x_2>0$.
We evaluate the virtual--real and double-real contributions in
impact-parameter space with an exponential rapidity regulator.
After soft subtraction and renormalization of the coupling and
the three-parton operator, the double pole cancels. The sum is
independent of the rapidity regulator through $O(\epsilon^0)$.
We give the remaining single pole and the finite term as
distributions in the two momentum fractions.
\end{abstract}

\maketitle
\allowdisplaybreaks

\section{Introduction}

Transverse-momentum-dependent (TMD) parton distributions enter the
factorization of semi-inclusive deep-inelastic scattering (SIDIS) and
Drell--Yan production when the measured transverse momentum $q_T$ is
much smaller than the hard scale $Q$~\cite{Ji:2004wu,Ji:2004xq}.
Twist-two TMD distributions enter at leading power in $q_T/Q$.
For reviews of their theory and phenomenology, see
Refs.~\cite{Collins:2011zzd,Angeles-Martinez:2015sea,AbdulKhalek:2021gbh,AbdulKhalek:2022hcn,Scimemi:2019mlf,Boussarie:2023izj}.
At the first subleading power, the $\cos\phi$ modulation of the
unpolarized cross section provides an example in which
quark--gluon--quark correlations enter alongside kinematic
corrections involving twist-two TMDs.

At tree level, this SIDIS cross section has been expressed in terms of twist-two and twist-three TMD distributions in Refs.~\cite{Mulders:1995dh,Boer:2003cm,Bacchetta:2004zf,Bacchetta:2006tn}; related analyses have been carried out for electron--positron annihilation~\cite{Boer:1997mf} and Drell--Yan production~\cite{Lu:2011th}. Beyond tree level, Ref.~\cite{Chen:2016hgw} calculated an unpolarized twist-three quark TMD at \(O(\alpha_s)\) and derived its Collins--Soper equation using off-light-cone gauge links. More recently, factorization at next-to-leading power has been formulated using the background-field method~\cite{Vladimirov:2021hdn}, soft-collinear effective theory~\cite{Ebert:2021jhy}, and the Collins--Soper--Sterman formalism~\cite{Gamberg:2022lju}, while the renormalization-group and Collins--Soper equations for twist-three TMD distributions have been studied in Refs.~\cite{Vladimirov:2021hdn,Rodini:2022wki,Rodini:2023plb,Liu:2024yee}.

One way to test these factorization formulas is to compare the
TMD and collinear calculations of the $\cos\phi$ modulation
in the overlap region $\Lambda_{\rm QCD}\ll q_T\ll Q$.
Such comparisons have been made at twist three in
Refs.~\cite{Bacchetta:2008xw,Bacchetta:2019qkv}. Extending
them to higher orders requires perturbative results for the
three-parton distributions. For a quark target, the combination
$k_{3\perp}^\mu(f_F^\perp-i g_F^\perp)$ is known at leading
order (LO)~\cite{Xu:2026zzm}. The corresponding
two-parton distribution $k_\perp^\mu f^\perp(x,k_T)$ has been
calculated at next-to-leading order (NLO)~\cite{Xu:2026zzm}.
The QCD equation of motion relates the latter to the twist-two
quark distribution and a longitudinal moment of the three-parton
correlator. This moment integrates over the gluon fraction $x_2$.
Hard coefficients that depend on $x_2$ require the correlator
before this integration.

Here we calculate the NLO correction to
$k_{3\perp}^\mu(f_F^\perp-i g_F^\perp)$ for a massless quark
target, keeping both momentum fractions in the region
$x_3=x_1+x_2>0$. Since the leading term is of order $\alpha_s$,
the NLO calculation consists of virtual--real and double-real
contributions at $O(\alpha_s^2)$, which we evaluate in
impact-parameter space. The diagrams below illustrate how the
longitudinal measurements affect the calculation. In the
virtual--real example, the measurement of $x_2$ fixes a component
of the loop momentum and generates a derivative of the measurement
delta function in the tensor reduction. In the double-real example,
it fixes the sharing of plus momentum between the two cut gluons.

We regulate rapidity divergences with an exponential weight on
the cut state~\cite{Li:2016axz,Luo:2019hmp,Luo:2019bmw,Luo:2019szz,Luo:2020epw,Ebert:2020yqt,Ebert:2020qef}.
The available plus momentum tends to zero as $x_3\to1$, so the
small-$\tau$ expansion at fixed $x_3<1$ need not describe the
endpoint. We expand in $\tau$ at fixed $\epsilon$ in the sense of
distributions and then expand in $\epsilon$. Keeping the endpoint
terms in the sum of diagrams and counterterms gives contributions
proportional to $\delta(1-x_3)$ in both the single pole and the
finite term.

The paper is organized as follows. Section~\ref{sec:definitions} defines the correlator and the
transverse projection used in dimensional regularization.
Section~\ref{sec:calculation} works through the two examples
and gives the bare NLO result. In Sec.~\ref{sec:subtraction} we
combine it with the subtractions and discuss the pole and regulator
cancellations. Section~\ref{sec:conclusions} summarizes the results.
The coefficients for each momentum region are collected in
Appendix~\ref{app:full-coefficients}.

\section{Definition of the correlator and dimensional conventions}
\label{sec:definitions}
We use light-cone coordinates
\begin{equation}
 a^\mu=(a^+,a^-,a_\perp),\qquad
 a^\pm=\frac{a^0\pm a^3}{\sqrt2},\qquad
 a^2=2a^+a^- -a_T^2,
 \label{eq:lightcone}
\end{equation}
with $g^{+-}=1$, $g^{ij}=-\delta^{ij}$, and
$a_T^2=-a_\perp^2$. We introduce two lightlike vectors,
$n^\mu=(0,1,0_\perp)$ and $l^\mu=(1,0,0_\perp)$, satisfying
$n\cdot l=1$. In the collinear approximation, the target momentum
is given by $p^\mu=p^+l^\mu$, which is also the exact momentum of
the massless quark target in our perturbative calculation.
In dimensional regularization, we have
\begin{equation}
 d_T=d-2=2-2\epsilon,\qquad
 g_\perp^{\mu\nu}=g^{\mu\nu}-n^\mu l^\nu-l^\mu n^\nu.
\end{equation}
The transverse antisymmetric tensor in four dimensions is defined as
$\epsilon_\perp^{\mu\nu}=\epsilon^{\alpha\beta\mu\nu}l_\alpha n_\beta$.
For an unpolarized hadron $h_A$, we define the unsubtracted
quark--gluon--quark correlator following
Refs.~\cite{Rodini:2022wki,Liu:2024yee},
\begin{align}
\Phi_{F,ij}^{\mu}(x_1,x_2,k_{3\perp})={}&ig_s\int\frac{\dd\eta}{2\pi}
 \frac{\dd\xi^-\dd^{d-2}\xi_\perp}{(2\pi)^{d-1}}
 e^{-i\xi\cdot k_3+i\eta n\cdot k_2}\nonumber\\
&\times\langle h_A|\bar\psi_j(\xi)  \mathcal L_n^\dagger(\xi)  \mathcal L_n(\eta n)
 G^{+\mu}(\eta n)  \mathcal L_n^\dagger(\eta n)  \mathcal L_n(0)\psi_i(0)|h_A\rangle_{\xi^+=0},\\
  \mathcal L_n(\xi)={}&\mathcal P\exp\left[-ig_s\int_0^\infty\dd\lambda\,
 n\cdot A(\xi+\lambda n)\right].
\end{align}
The coupling convention is $D_\mu=\partial_\mu+ig_sA_\mu$, with $A_\mu=A_\mu^aT^a$. The fractions obey $k_i^+=x_ip^+$ and $k_3=k_1+k_2$, so $x_3=x_1+x_2$. $\mathcal P$ denotes path ordering. Transverse gauge links at
light-cone infinity are implicit in the gauge-invariant
definition~\cite{Ji:2002aa,Belitsky:2002sm}. Under the boundary
conditions used in our Feynman-gauge calculation, these links
do not contribute to the diagrams considered here.

Following Ref.~\cite{Liu:2024yee}, we project out the combination
$f_F^\perp-i g_F^\perp$ according to
\begin{equation}
 \frac1{2x_3}\operatorname{Tr}
 \left[\Phi_{F\nu}(g_\perp^{\mu\nu}
 +i\epsilon_\perp^{\mu\nu}\gamma_5)\gamma^+\right]
 =k_{3\perp}^\mu(f_F^\perp-ig_F^\perp).
 \label{eq:qgq-trace}
\end{equation}
In impact-parameter space, we define the Fourier transform of a
scalar TMD by
\begin{equation}
 \widetilde f(x,b_T)=\int\dd^{d_T}k_\perp\,
 e^{ik_\perp\cdot b_\perp}f(x,k_T),\qquad
 b_T^2=-b_\perp^2,
 \label{eq:fourier-definition}
\end{equation}
with $k_\perp\cdot b_\perp=- k_T\cdot b_T$.
Introducing the transverse derivative
\begin{equation}
 \widetilde f^{(1)}(x,b_T)
 =-\frac{2}{M_A^2}\frac{\partial\widetilde f(x,b_T)}{\partial b_T^2},
 \label{eq:derivative-definition}
\end{equation}
we obtain
\begin{equation}
 \int\dd^{d-2}k_\perp\,e^{ik_\perp\cdot b_\perp}
 k_\perp^\mu f(x,k_T)
 =-iM_A^2b_\perp^\mu\widetilde f^{(1)}(x,b_T).
 \label{eq:vector-fourier}
\end{equation}
The transverse-vector projection therefore satisfies
\begin{equation}
\int\dd^{d_T}k_{3\perp}
 e^{ik_{3\perp}\cdot b_\perp}k_{3\perp}^\mu
 (f_F^\perp-i g_F^\perp)(x_1,x_2,k_{3T})=-iM_A^2b_\perp^\mu(\widetilde f_F^{\perp(1)}-i\widetilde g_F^{\perp(1)})(x_1,x_2,b_{T}).
\end{equation}

We use the abbreviations
\begin{equation}
  L_b=\ln\frac{b_T^2\mu^2e^{2\gamma_E}}4,
 \quad a_s=\frac{\alpha_s}{4\pi},\quad C_F=\frac{N_c^2-1}{2N_c},\quad C_A=N_c.
\end{equation}
In the $\overline{\mathrm{MS}}$ scheme each power of the bare
coupling $\alpha_s$ carries the factor
$(\mu^2 e^{\gamma_E}/4\pi)^\epsilon$. To specify the transverse
projection in dimensional regularization, we first rewrite the
projector in Eq.~\eqref{eq:qgq-trace} in four dimensions as \cite{Xu:2026zzm}
\begin{equation}
 (g_\perp^{\mu\nu}+i\epsilon_\perp^{\mu\nu}\gamma_5)\gamma^+
 =\gamma_\perp^\mu\gamma_\perp^\nu\gamma^+.
 \label{eq:projector}
\end{equation}
We continue the Dirac product on the right-hand side to all
$d_T=2-2\epsilon$ transverse dimensions. This prescription avoids
extending the two-dimensional Levi-Civita tensor to noninteger
dimensions. The resulting $\epsilon$ dependence of the LO
numerator enters the finite part of the NLO result through
the counterterms.

\section{Bare correlator and endpoint expansion}
\label{sec:calculation}
At $O(\alpha_s^2)$ we separate the bare result into virtual--real
(VR) diagrams with one cut particle and double-real (RR) diagrams
with two cut particles. We include the quark and ghost contributions
required in covariant gauge. The rapidity regulator multiplies the
real-emission phase space by the weight~\cite{Li:2016axz,Liu:2024yee}
\begin{equation}
 \exp[-b_0\tau\sum_{j\in \bar X}(\ell_j^++\ell_j^-)],\qquad b_0=2e^{-\gamma_E},
\end{equation}
where the sum runs over all particles in the cut state $\bar X$.
For each endpoint contribution we take the $\tau\to0$ asymptotic
expansion at fixed $\epsilon$ in the domain of convergence.
We then analytically continue the result to a neighborhood of
$\epsilon=0$ and expand in $\epsilon$.

\subsection{Leading-order result}

For $0<x_3<1$, the leading contribution before removal of the regulator reads~\cite{Xu:2026zzm}
\begin{align}
(\widetilde f_F^{\perp(1)}-i\widetilde g_F^{\perp(1)})(x_1,x_2,b_T)\Big\vert_{ \textrm{LO} }=& -\frac{\alpha_s C_F }{\pi b_T^2 x_3 M_A^2}
 \delta(x_1-1)\,e^{\epsilon(L_b-\gamma_E)}[1-\epsilon(1-x_3)]\nonumber\\
&\hspace{-2cm}\times
 e^{-b_0\tau P_A^+(1-x_3)}
\left[\Gamma(1-\epsilon)-
 \Gamma\left(1-\epsilon,\frac{b_T^2p^+(1-x_3)}{2b_0\tau}\right)\right].
\label{eq:born}
\end{align}
Taking the ordered limit $\tau\to0$ and then expanding in $\epsilon$ gives
\begin{align}
(\widetilde f_F^{\perp(1)}-i\widetilde g_F^{\perp(1)})(x_1,x_2,b_T)\Big\vert_{ \textrm{LO} } =& -\frac{\alpha_s C_F }{\pi b_T^2 x_3 M_A^2}
 \delta(1-x_3+x_2) \nonumber\\
&\hspace{-2cm}\times\Big[ 1+\epsilon[L_b-1+x_3]
+\epsilon^2\Big(\frac{L_b^2}{2}-(1-x_3)L_b+\frac{\pi^2}{12}\Big)+O(\epsilon^3)\Big].
\label{eq:bornexpand}
\end{align}
The Born term fixes $x_2=x_3-1$. We keep it through
$O(\epsilon^2)$ because this term multiplies the double poles
of the soft and operator counterterms and contributes to the
finite NLO coefficient.


\subsection{Virtual--real contribution}
\label{app:examples}

\begin{figure}[htbp]
\centering
\begin{minipage}[b]{.45\textwidth}
\centering
\includegraphics[width=\linewidth]{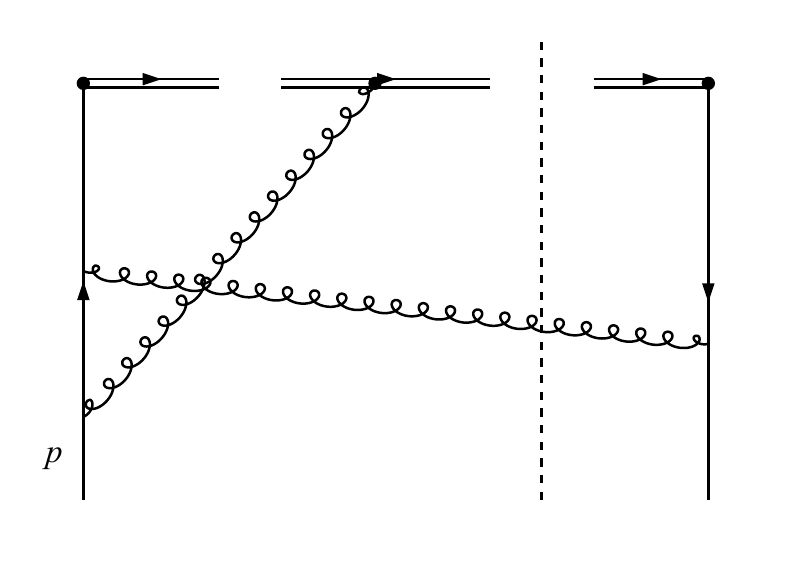}\par
(a)
\end{minipage}
\begin{minipage}[b]{.45\textwidth}
\centering
\includegraphics[width=\linewidth]{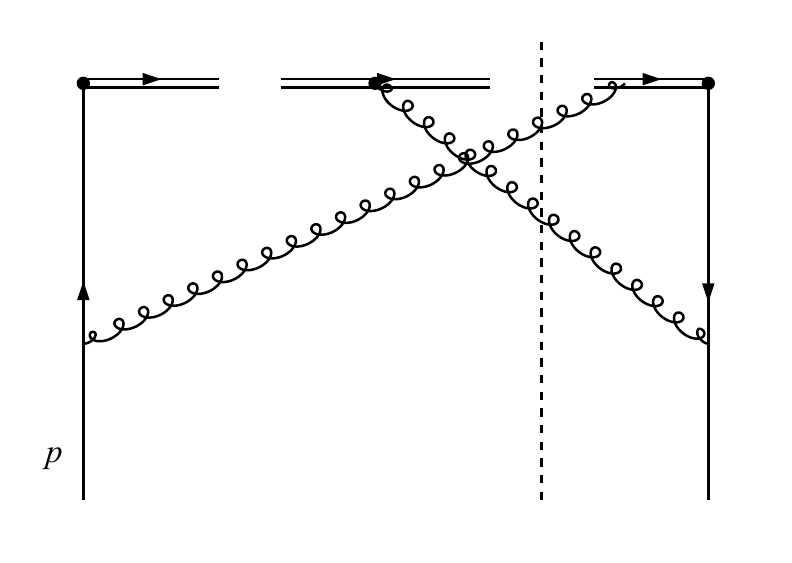}\par
(b)
\end{minipage}
\caption{Representative NLO diagrams. In (a) a single gluon crosses
the cut and the triangle forms a virtual correction. In (b) two
gluons cross the cut. Filled dots denote operator insertions.}
\label{fig:examples}
\end{figure}

We use Fig.~\ref{fig:examples}(a) to illustrate the treatment of
a longitudinal constraint on the loop momentum, and
Fig.~\ref{fig:examples}(b) to illustrate a constraint on the
two-gluon phase space. Both calculations use the projector
in Eq.~\eqref{eq:projector}. With
$\Gamma^{\rho}_{\nu}=\gamma_{\perp}^\rho\gamma_{\perp\nu}\gamma^+$,
the field-strength insertion is
\begin{equation}
 E^{\nu\alpha}(q)=-x_2P_A^+g_\perp^{\nu\alpha}-q_\perp^\nu n^\alpha.
 \label{eq:example-field-strength-rule}
\end{equation}
Here $q$ is the gluon momentum at the insertion. We keep it distinct
from the momentum $-k_2$ entering the operator along the Wilson line
until we impose momentum conservation at the vertex. We include the
operator coupling $ig_{s,0}$ once in the scalar factor. Both diagrams
have the same ordered color trace,
\begin{equation}
 \sum_{a,b}\operatorname{tr}(T^aT^bT^aT^b)
 =\left(C_F-\frac{C_A}{2}\right)\frac{N_c^2-1}{2}
 =-\frac{N_c^2-1}{4N_c}.
 \label{eq:example-color}
\end{equation}

In Fig.~\ref{fig:examples}(a), let $\ell$ and $r$ denote the
cut-gluon and loop momenta, respectively. The quark adjacent to
the cut carries momentum $k=p-\ell$. The three loop denominators
are $r^2$, $(k-r)^2$, and $(p-r)^2$. The propagator on the
conjugate side has denominator $k^2-i0$. Before reduction of the
Dirac trace, the numerator reads
\begin{align}
 T_{(a)}^{\rho}={}&E^{\nu\alpha}(-r)g_{\alpha\alpha'}g_{\beta\beta'}
 \operatorname{Tr}\!\left[(\slashed k-\slashed r)\gamma^\beta
 (\slashed p-\slashed r)\gamma^{\alpha'}\slashed p
 \gamma^{\beta'}\slashed k\Gamma^\rho_{\nu}\right].
\label{eq:raw74}
\end{align}
The corresponding scalar Feynman-rule product, with the cut polarization sign and the target average included, is
\begin{align}
 S_{(a)}={}&\frac{1}{2N_c}\frac{-i}{r^2+i0}(-1)
 \frac{i}{(k-r)^2+i0}\frac{i}{(p-r)^2+i0}
 \frac{-i}{k^2-i0}
 (-g_{s,0})(-ig_{s,0})^2(ig_{s,0})\nonumber\\
 ={}&-\frac{ig_{s,0}^4}{2N_c
 (r^2+i0)((k-r)^2+i0)((p-r)^2+i0)(k^2-i0)},
\end{align}
where, to the accuracy needed in this diagram, $g_{s,0}^2=g_{s}^2(\mu^2e^{\gamma_E}/4\pi)^\epsilon$.
It follows that the graph contribution is
\begin{align}
 \mathcal H_{(a)}^{\rho}(b)={}&
 \frac{1}{2x_3}\sum_{a,b}\operatorname{tr}(T^aT^bT^aT^b)
 \int\frac{\dd^d\ell}{(2\pi)^d}2\pi\delta_+(\ell^2)
 \int\frac{\dd^dr}{(2\pi)^d}S_{(a)}T_{(a)}^{\rho}\nonumber\\
 &\times\delta(x_3p^+-k^+)\delta(x_2p^+-r^+)
 e^{-b_0\tau(\ell^++\ell^-)}e^{ik_\perp\cdot b_\perp}.
\label{eq:full74}
\end{align}
Only the real gluon carries the exponential weight. Its on-shell condition and the $x_3$ measurement fix
\begin{equation}
 \ell^+=(1-x_3)p^+,\qquad
 \ell^-=\frac{ k_{3T}^2}{2(1-x_3)p^+},\qquad
 k^2=-\frac{ k_{3T}^2}{1-x_3}.
\end{equation}

For the loop integral, we introduce Feynman parameters $\alpha_0+\alpha_1+\alpha_2=1$ and shift $r\to r+\bar r$, with $\bar r=\alpha_1p+\alpha_2k$. The quadratic denominator becomes $r^2-\Delta+i0$, where
\begin{equation}
 \Delta=\frac{ k_{3T}^2}{1-x_3}\alpha_0\alpha_2.
\end{equation}
The shift also changes the argument of the measurement delta
function to $x_2p^+-r^+-\bar r^+$. We introduce a dimensionless
variable $X$ in place of $x_2$ in this delta function alone.
In this way the derivative generated by the loop integration
leaves the explicit $x_2$ in the field-strength vertex unchanged.
Denoting the unshifted numerator in Eq.~\eqref{eq:raw74} by $N(r)$,
we obtain two coefficients,
\begin{align}
 A_0={}&\frac{1}{p^+}
 \left[N(\bar r)-\frac{\Delta}{4\epsilon}
 \left.\partial_r^2N(r)\right|_{r=\bar r}\right],\\
 A_1={}&-\frac{1}{(p^+)^2}
 \left[-\frac{\Delta}{2\epsilon}(n\cdot\partial_r)N(r)
 +\frac{\Delta^2}{8\epsilon(\epsilon-1)}
 (n\cdot\partial_r)\partial_r^2N(r)
 \right]_{r=\bar r}.
 \label{eq:vr-measured-two-coefficients}
\end{align}
We differentiate the numerator with respect to $r$ before setting
$r=\bar r$. The factors $-\Delta/(2\epsilon)$ and
$\Delta^2/[4\epsilon(\epsilon-1)]$ follow from the rank-two and
rank-four tensor integrals,
\begin{align}
 \frac{\int\dd^dr\,r^\mu r^\nu(r^2-\Delta+i0)^{-3}}{
       \int\dd^dr\,(r^2-\Delta+i0)^{-3}}
 &=-\frac{\Delta}{2\epsilon}g^{\mu\nu},\nonumber\\
 \frac{\int\dd^dr\,r^\mu r^\nu r^\rho r^\sigma(r^2-\Delta+i0)^{-3}}{
       \int\dd^dr\,(r^2-\Delta+i0)^{-3}}
 &=\frac{\Delta^2}{4\epsilon(\epsilon-1)}
 (g^{\mu\nu}g^{\rho\sigma}
 +g^{\mu\rho}g^{\nu\sigma}
 +g^{\mu\sigma}g^{\nu\rho}).
\label{eq:74-measured-tensor-moments}
\end{align}
Consequently, the loop contribution of Fig.~\ref{fig:examples}(a) is obtained from
\begin{align}
 -\frac{i\Gamma(1+\epsilon)}{(4\pi)^{2-\epsilon}}
 \left.\int[\dd\alpha] \,\Delta^{-1-\epsilon}
 \left[A_0\delta(X-\alpha_1-x_3\alpha_2)
 +A_1\partial_X\delta(X-\alpha_1-x_3\alpha_2)
 \right]\right|_{X=x_2},
 \label{eq:vr-triangle-parameter-result}
\end{align}
where $[\dd\alpha]=\prod_{i=0}^2\dd\alpha_i\,\theta(\alpha_i)
\delta(1-\alpha_0-\alpha_1-\alpha_2)$. The derivative with respect
to $X$ acts on the measurement delta function at fixed $x_2$.

With the transverse projection in Eq.~\eqref{eq:projector},
the two coefficients take the form
\begin{align}
A_0={}&16\ell_\perp^\rho p^+\Big[
 \frac{\Delta}{\epsilon}(-1+\alpha_1-x_3\alpha_2)
 +\Delta(2-\alpha_1+x_2)
 +\alpha_2 k_{3T}^2(\alpha_0+\alpha_1\alpha_2)\nonumber\\
&+\epsilon\Big(-\alpha_0\alpha_2 k_{3T}^2-\Delta(1-x_3)
 +\frac{\alpha_1\alpha_2 k_{3T}^2x_2}{1-x_3}-2\Delta x_2\Big)
 +\epsilon^2x_2\Big(\frac{\alpha_0\alpha_2 k_{3T}^2}{1-x_3}+\Delta\Big)\Big],\\
A_1={}&-16\Delta\ell_\perp^\rho p^+x_2
 [(1-\epsilon)\alpha_1+\epsilon x_3(1-\alpha_2)].
\end{align}
The measurement fixes $\alpha_1=X-x_3\alpha_2$, and the
simplex constraint gives $\alpha_0=1-X-(1-x_3)\alpha_2$.
Requiring all three parameters to be nonnegative restricts the
remaining integration to
\begin{equation}
 0\leq\alpha_2\leq
 \min\left(\frac{X}{x_3},\frac{1-X}{1-x_3}\right),\qquad 0<X<1.
\end{equation}
For a monomial $\alpha_0^m\alpha_1^n\alpha_2^h$, the remaining
parameter integral has two forms. For $0<X<x_3$,
\begin{align}
 &\int_0^{X/x_3}\dd\alpha_2\,
 (1-X-(1-x_3)\alpha_2)^m
 (X-x_3\alpha_2)^n\alpha_2^h\nonumber\\
 =& \left(\frac{X}{x_3}\right)^{h+1}X^n(1-X)^m
 B(h+1,n+1) {}_2F_1\!\left(-m,h+1;h+n+2;
 \frac{(1-x_3)X}{x_3(1-X)}\right).
\end{align}
For $x_3<X<1$,
\begin{align}
 &\int_0^{(1-X)/(1-x_3)}\dd\alpha_2\,
 (1-X-(1-x_3)\alpha_2)^m
 (X-x_3\alpha_2)^n\alpha_2^h\nonumber\\
 =&\left(\frac{1-X}{1-x_3}\right)^{h+1}(1-X)^mX^n
 B(h+1,m+1) {}_2F_1\!\left(-n,h+1;h+m+2;
 \frac{x_3(1-X)}{(1-x_3)X}\right).
\end{align}
The factor $\Delta^{-1-\epsilon}$ in
Eq.~\eqref{eq:vr-triangle-parameter-result} gives the powers
$m=h=-1-\epsilon$ and $n=0$ before multiplication by the
numerator. Each monomial in $A_0$ or $A_1$ shifts these powers
accordingly.

To evaluate the measured derivative, we write the coefficient of
$\partial_X\delta$ as
\begin{align}
 J_1(X;x_2)={}&\int_0^{\min(X/x_3,(1-X)/(1-x_3))}\dd\alpha_2\,
 \left.\Delta^{-1-\epsilon}A_1\right|_ {
 \alpha_1=X-x_3\alpha_2,\;\alpha_0=1-X-(1-x_3)\alpha_2},
 \label{eq:74-J1-support}
\end{align}
where the $x_2$ appearing inside $A_1$ is held fixed. The
second term in Eq.~\eqref{eq:vr-triangle-parameter-result} is then
$[\partial_X J_1(X;x_2)]_{X=x_2}$. The hypergeometric function can be differentiated using
\begin{equation}
 \frac{\dd}{\dd X}{}_2F_1(a,b;c;z(X))
 =\frac{ab}{c}\,z'(X)\,{}_2F_1(a+1,b+1;c+1;z(X)).
 \label{eq:74-2f1-derivative}
\end{equation}
The upper limit in Eq.~\eqref{eq:74-J1-support} changes at $X=x_3$.
We differentiate each branch including its moving upper limit and
retain any boundary term from the junction. At singular endpoints
we define the derivative by analytic continuation in $\epsilon$
before expanding around $\epsilon=0$.

It remains to integrate over the real-gluon phase space in
Eq.~\eqref{eq:full74} with the transverse Fourier phase. The
on-shell condition gives the exponential weight

\begin{align}
 \exp\!\left[
 -b_0\tau\left((1-x_3)p^++
 \frac{ k_{3T}^2}{2(1-x_3)p^+}\right)\right].
 \label{eq:74-Fourier-regulated}
\end{align}
At fixed $p^+$ the factor $e^{-b_0\tau(1-x_3)p^+}$ tends uniformly
to unity for $0\leq x_3\leq1$. The second factor depends on
$\tau k_{3T}^2/(1-x_3)$, so its expansion at fixed $x_3<1$ need
not be valid near $x_3=1$. For terms singular at this endpoint
we use the distributional expansion~\cite{Luo:2019hmp}, valid for
a positive dimensionless parameter $\rho$ tending to zero,
\begin{equation}\label{eq:tau-expand}
 \frac{e^{-\rho/(1-x_3)}}{1-x_3}
 =-(\ln\rho+\gamma_E)\delta(1-x_3)
  +\left[\frac1{1-x_3}\right]_+ +O(\rho),
 \qquad \rho\to0^+.
\end{equation}
The subtraction at the lower endpoint is defined by the
unit-interval plus prescription
\begin{equation}
 \int_0^1\dd u\,\left[\frac{\ln^n u}{u}\right]_+\varphi(u)
 =\int_0^1\dd u\,\frac{\ln^n u}{u}
       [\varphi(u)-\varphi(0)].
 \label{eq:plus-distribution-definition-1}
\end{equation}
Any additional factors, such as $(1-x_3)^{a\epsilon}$, must be retained in the asymptotic expansion.

For the present graph the integrand contains no \(1/(1-x_3)\)
singularity: the low branch scales as \((1-x_3)^{\epsilon}\), while the high
branch contributes only at \(O(1-x_3)\) after the \(x_2\) measure.
These power counts support taking the ordered $\tau\to0$ limit in
the interior of the two branches.

We express the final results of both examples as joint distributions in $(v,t)$, with
\begin{equation}
 t=1-x_3,\qquad v=1-x_3+x_2,\qquad x_2=v-t,\qquad x_3=1-t .
\end{equation}
The absolute value of the Jacobian is unity. We integrate against
a smooth test function $f(v,t)$ with support away from $t=1$,
performing the $v$ integration first. Since the longitudinal measure $\dd v \dd t$ may compensate a singular prefactor, the integration measure must be included when analyzing the pole structure of the distribution. We factor out the same vector from both diagrams,
\begin{equation}
 \mathcal C_0^\rho=\frac{i\alpha_s^2(N_c^2-1)}{16\pi^2 N_c^2(1-t)}
 \frac{b_T^\rho}{b_T^2}.
\end{equation}
With $0<t<1$ (or
$0<x_3<1$), the transverse integral for Fig.~\ref{fig:examples}(a) gives
\begin{align}
 \mathcal H_{(a)}^\rho={}&\mathcal C_0^\rho
 \big[\theta(v-t)\theta(1-v) A_<(v,t)
 +\theta(v-1)\theta(1+t-v) A_>(v,t)\big]+O(\epsilon),\\
 A_<={}&\frac{2(v-t)}{1-t}
 \left[\frac1\epsilon+2L_b-\ln\frac{(v-t)(1+t-v)}{(1-t)t}-t\right]\nonumber\\
 &+\frac{2(1-v)}{(1-t)t}\ln\frac{1-v}{(1-t)(1+t-v)},\\
 A_>={}&\frac{2(1+t-v)}{t}
 \left[\frac1\epsilon+2L_b-2\ln\frac{1+t-v}{t}-t\right].
\end{align}
To examine the apparent $1/t$ singularity in the second term
of $A_<$, we set $u=1-v$ and expand at fixed $0<v<1$. We find
\begin{equation}
\ln\frac{1-v}{(1-t)(1+t-v)}
=t-\frac{t}{u}+O(t^2),
\label{eq:A-less-log-linear}
\end{equation}
so this term tends to $-2v$. The first term of $A_<$ grows only
logarithmically as $t\to0$. In the upper interval the substitution
$v=1+ty$ gives $(1+t-v)/t=1-y$ and $\dd v=t\,\dd y$.
The integral over this interval is therefore of order $t$ for
a smooth test function.

\subsection{Double-real contribution}

In Fig.~\ref{fig:examples}(b), the cut gluon with momentum
$\ell_1$ couples to the field-strength insertion and the one
with momentum $\ell_2$ to the Wilson line. The measurements of
$x_2$ and $x_3$ fix the longitudinal kinematics,
\begin{equation}
 \ell_1^+=-x_2p^+,\qquad
 \ell_2^+=(1-x_3+x_2)p^+,\qquad
 k=p-\ell_1-\ell_2.
\end{equation}
For $0<x_3<1$, both cut gluons have positive plus momentum in the region $x_3-1<x_2<0$. We define
\begin{equation}
 \hat x=-\frac{x_2}{1-x_3},\qquad 0<\hat x<1,
\end{equation}
so that $\ell_1^+=(1-x_3)\hat x p^+$ and
$\ell_2^+=(1-x_3)(1-\hat x)p^+$. We separate the total
and relative transverse momenta by writing
\begin{equation}
 \bm\ell_{1T}=-(r+\hat xK),\qquad
 \bm\ell_{2T}=r-(1-\hat x)K,\qquad K=\bm k_{3T}.
 \label{eq:real-transverse-routing}
\end{equation}
Both $r$ and $K$ are Euclidean transverse vectors. In these
variables, the squared gluon transverse momenta are
\begin{equation}
 L\equiv \ell_{1T}^2=(r+\hat xK)^2,\qquad
 R\equiv \ell_{2T}^2 =(r-(1-\hat x)K)^2.
 \label{eq:real-denominators}
\end{equation}
The on-shell conditions fix the sum of the two minus components,
\begin{equation}
 \ell_1^-+\ell_2^-=
 \frac{K^2+r^2/[\hat x(1-\hat x)]}{2(1-x_3)p^+}.
\end{equation}
This sum enters the exponential weight together with the total
plus momentum. The uncut quarks carry momenta $p-\ell_2$ and
$p-\ell_1$, so the ordered Dirac trace is
\begin{align}
 T_{(b)}^{\rho}={}&E^{\nu\alpha}(\ell_1)
 g_{\alpha\alpha'}g_{\beta\beta'}n^{\beta'}
 \operatorname{Tr}\!\left[(\slashed p-\slashed\ell_2)
 \gamma^\beta\slashed p\gamma^{\alpha'}
 (\slashed p-\slashed\ell_1)\Gamma^\rho_{\nu}\right],
\end{align}
with scalar factor
\begin{align}
 S_{(b)}={}&\frac{(-1)^2}{2N_c}
 \frac{-i}{\ell_2^+-i0}
 \frac{i}{(p-\ell_2)^2+i0}
 \frac{-i}{(p-\ell_1)^2-i0}
 (-g_{s,0})(ig_{s,0})(-ig_{s,0})(ig_{s,0})\nonumber\\
 ={}&-\frac{g_{s,0}^4}{2N_c
 (\ell_2^+-i0)((p-\ell_2)^2+i0)((p-\ell_1)^2-i0)}.
\end{align}
Evaluating the trace in $d$ dimensions and imposing the two
on-shell conditions, we obtain
\begin{align}
&\sum_{a,b}\operatorname{tr}(T^aT^bT^aT^b)S_{(b)}T_{(b)}^{\rho}
 =\frac{g_{s,0}^4(N_c^2-1)(p^+)^2}{N_c^2LR}\nonumber\\
&\quad\times(1-x_3)\hat x
 [(1-x_3)(1-\hat x)-1]
 [2+(d-4)(1-x_3)\hat x] \,\ell_{1\perp}^{\rho}.
 \label{eq:real-234-numerator}
\end{align}
Here we used
\begin{align}
 (p-\ell_1)^2=-\frac{L}{t\hat x},\qquad
 (p-\ell_2)^2=-\frac{R}{t(1-\hat x)}.
 \label{eq:propagator-derivation}
\end{align}
Here $t=1-x_3$ and $\hat x=-x_2/t$.

Combining these results, the contribution of Fig.~\ref{fig:examples}(b) can be written as
\begin{align}
 \mathcal H_{(b)}^\rho(b)={}&\frac{1}{2x_3}
 \sum_{a,b}\operatorname{tr}(T^aT^bT^aT^b)
 \int\prod_{i=1}^2\left[
 \frac{\dd^d\ell_i}{(2\pi)^d}2\pi\delta_+(\ell_i^2)\right]
 S_{(b)}T_{(b)}^\rho\nonumber\\
 &\times\delta(x_2p^++\ell_1^+)
 \delta(x_3p^+-p^++\ell_1^++\ell_2^+)
 e^{-b_0\tau\sum_i(\ell_i^++\ell_i^-)}
 e^{ik_\perp\cdot b_\perp}.
 \label{eq:fullrealexamples}
\end{align}
The on-shell conditions fix the minus components and the $x_3$
measurement fixes the total plus momentum. Before imposing the
$x_2$ measurement we write $\ell_1^+=(1-x_3)p^+y$, with phase-space
measure
\begin{equation}
 \frac{\dd y\,\dd^{d_T}K\,\dd^{d_T}r}
 {4(2\pi)^{2d_T+2}(1-x_3)p^+y(1-y)}.
\end{equation}
The remaining delta function $\delta(p^+[x_2+(1-x_3)y])$
sets $y=\hat x$ and supplies the Jacobian $1/[p^+(1-x_3)]$.
The measure thus becomes
\begin{equation}
 \frac{\dd^{d_T}K\,\dd^{d_T}r}
 {4(2\pi)^{2d_T+2}(1-x_3)^2(p^+)^2\hat x(1-\hat x)}.
\end{equation}
For the regulated Fourier integral, the weight is rewritten as
\begin{equation}
 \exp\!\left[-b_0\tau(1-x_3)p^+
 -\frac{b_0\tau}{2(1-x_3)p^+}
 \left(K^2+\frac{r^2}{\hat x(1-\hat x)}\right)
 -iK\cdot b_T\right].
 \label{eq:real-regulated-weight}
\end{equation}
Similarly, the factor $e^{-b_0\tau(1-x_3)p^+}$ can be set to unity at leading power in $\tau$. Using
\begin{align}
&L=\ell_{1T}^2, \quad R=\ell_{2T}^2, \quad K=-\bm \ell_{1T}-\bm \ell_{2T}, \nonumber\\
&K^2+\frac{r^2}{\hat x(1-\hat x)} = \frac{\ell_{1T}^2}{\hat x}+\frac{\ell_{2T}^2}{1-\hat x},
\end{align}
the regulated Fourier integral can be factorized as
\begin{align}
&\int \dd^{d_T}K\,\dd^{d_T}r \frac{\ell_{1\perp}^\rho}{LR} \exp\!\left[
 -\beta
 \left(K^2+\frac{r^2}{\hat x(1-\hat x)}\right)
 -iK\cdot b_T\right]\nonumber\\
 =&\left[ \int \dd^{d_T}\ell_{1T}\frac{\ell_{1\perp}^\rho}{\ell_{1T}^2} \exp\Big[- \frac{\beta\ell_{1T}^2}{\hat x}+i\ell_{1T}\cdot b_T \Big] \right]\left[ \int \dd^{d_T}\ell_{2T}\frac{1}{\ell_{2T}^2} \exp\Big[- \frac{\beta\ell_{2T}^2}{1-\hat x}+i\ell_{2T}\cdot b_T \Big] \right],
 \label{eq:factorized}
\end{align}
with
\begin{equation}
 \beta=\frac{b_0\tau}{2(1-x_3)p^+}.
\end{equation}
Gaussian integration gives
\begin{align}
 \int \dd^{d_T}\ell_{1T}\frac{\ell_{1\perp}^\rho}{\ell_{1T}^2} \exp\Big[- \frac{\beta\ell_{1T}^2}{\hat x}+i\ell_{1T}\cdot b_T \Big] =&\frac{i b_\perp^\rho}{2}\Big(\frac{b_T^2}{4\pi}\Big)^{\epsilon-1}\gamma\Big(1-\epsilon, \frac{b_T^2 \hat x}{4\beta}\Big), \\
  \int \dd^{d_T}\ell_{2T}\frac{1}{\ell_{2T}^2} \exp\Big[- \frac{\beta\ell_{2T}^2}{1-\hat x}+i\ell_{2T}\cdot b_T \Big] =&\pi\Big(\frac{b_T^2}{4\pi}\Big)^{\epsilon}\gamma\Big(-\epsilon, \frac{b_T^2 (1-\hat x)}{4\beta}\Big).
\end{align}
Here $\gamma(a,z)$ is the lower incomplete gamma function.

Combining these integrals yields
\begin{equation}
\begin{split}\label{eq:b-result}
\mathcal H_{(b)}^{\rho}
={}&
\frac{i g_{s,0}^{4}\left(N_{c}^{2}-1\right)\pi^{d_{T}}b_{\perp}^{\rho}}
{16x_{3}N_{c}^{2}(2\pi)^{2d_{T}+2}}
\left(\frac{b_T^2}{4}\right)^{1-d_{T}}
\frac{2\left(x_2-x_3\right)\left(1+x_2\epsilon  \right)}
{(1-x_3+ x_2)} \\
&\times
\gamma\!\left(1-\epsilon,
-\frac{b_T^2 p^{+} x_2}{2b_{0}\tau}\right)
\gamma\!\left(-\epsilon,
\frac{b_T^2 p^{+}(1-x_3+x_2)}{2b_{0}\tau}\right).
\end{split}
\end{equation}
For Fig.~\ref{fig:examples}(b), $-t<x_2<0$ becomes $0<v<t$.
We first expand in $\tau$ at fixed $\epsilon$ and then in $\epsilon$.
Writing $L_{\rm rap}=\ln[p^+t/(\mu^2\tau)]$, we obtain
\begin{align}
 \mathcal H_{(b)}^\rho=\mathcal C_0^\rho\bigg\{&
 -\frac{2}{\epsilon^2}\delta(v)
 +\frac{2}{\epsilon}\left([1/v]_{+,t}-1
 +(L_{\rm rap}+t-L_b)\delta(v)\right)\nonumber\\
 &+(4L_b-2t)[1/v]_{+,t}+2(1-2L_b-v+t)\nonumber\\
 &+\left[(4L_b-2t)L_{\rm rap}+2tL_b\right]\delta(v)
 \bigg\}+O(\epsilon).
\end{align}
The ordinary terms are restricted to $0<v<t$ and $0<t<1$.
For $n=0,1$ we define
\begin{equation}
 \int_0^t\dd v\,\left[\frac{\ln^n(v/t)}v\right]_{+,t}f(v,t)
 =\int_0^t\dd v\,\frac{\ln^n(v/t)}v\,[f(v,t)-f(0,t)] .
\end{equation}
The subtraction is taken at fixed $t$. For test functions supported
on $0\leq v\leq t$, the prescriptions with upper limits $t$ and
$1$ satisfy
\begin{equation}
\left[\frac{\ln^n v}{v}\right]_{+,t}
=
\left[\frac{\ln^n v}{v}\right]_{+}
-\frac{\ln^{n+1}t}{n+1}\,\delta(v),
\end{equation}
where the $\delta(v)$ term accounts for the subtraction over
$t<v<1$ in the unit-interval prescription.

\subsection{The bare result at NLO}

Summing the ordered cut diagrams for $x_3>0$ gives the bare NLO contribution

\begin{equation}\label{eq:bare-result}
(\widetilde f_F^{\perp(1)}-i\widetilde g_F^{\perp(1)})(x_1,x_2,b_T)\Big\vert_{ \textrm{NLO} }
=\mathcal N \sum_{j=-2}^{0}\epsilon^j
 (V_j+R_j)+O(\epsilon),
\end{equation}
with
\begin{equation}
\mathcal N=-\frac{\alpha_s^2}{8\pi^2b_T^2M_A^2}.
\end{equation}
The VR and RR coefficients $V_j$ and $R_j$ are listed in
Appendix~\ref{app:full-coefficients}.

\section{Soft subtraction and renormalization}
\label{sec:subtraction}

\subsection{Subtracted coefficient functions}
We first remove the soft contribution from the bare matrix element
in Eq.~\eqref{eq:bare-result}. Following
Refs.~\cite{Liu:2024yee,Xu:2026zzm}, we define the soft-subtracted
matrix element by
\begin{equation}
 H_B^{\mathrm{sub}}(x_1,x_2,b_T)
 =\frac{H_B(x_1,x_2,b_T)}{\sqrt{\mathcal S_{\mathrm{LP},B}(b_T)}}.
 \label{eq:soft-subtraction-prescription}
\end{equation}
The leading-power soft function is given by
\begin{equation}
 \mathcal S_{\mathrm{LP},B}(b_T)
 =\frac1{N_c}\operatorname{Tr}\langle0|
 \mathcal L_l(b_\perp)\mathcal L_n^\dagger(b_\perp)
 \mathcal L_n(0)\mathcal L_l^\dagger(0)|0\rangle,
 \label{eq:soft-function}
\end{equation}
where the Wilson lines and rapidity regulator are chosen consistently with those in the collinear matrix element. Throughout this section, the subscripts $B$ and $R$ denote bare and UV-renormalized quantities, respectively.
With
$\mathcal S_{\mathrm{LP},B}(b_T)=1+a_s s_1+\cdots$, the one-loop
coefficient through $O(\epsilon^0)$ reads~\cite{Li:2016axz,Luo:2019hmp}
\begin{equation} \label{eq:S}
s_1=C_F\left[\frac4{\epsilon^2}-\frac{4L_\nu}{\epsilon}
-2L_b^2-4L_bL_\nu-\frac{\pi^2}{3}\right],\qquad
L_\nu=\ln\frac{\nu^2}{2\mu^2},\quad\nu=1/\tau.
\end{equation}

For the coupling constant we use the $\overline{\mathrm{MS}}$ relation
\begin{equation}
 \alpha_{s,0}=\left(\frac{\mu^2e^{\gamma_E}}{4\pi}\right)^\epsilon
 \alpha_s(\mu)
 \left[1-\frac{\beta_0a_s}{\epsilon}+O(a_s^2)\right],
 \label{eq:beta0-color-factors}
\end{equation}
where $\beta_0=(11C_A-4T_F n_f)/3$, $T_F=1/2$.

We determine the operator counterterm from the one-loop evolution
equation for $\widetilde f_{F}^{\perp(1),\mathrm{sub}}
-i\widetilde g_{F}^{\perp(1),\mathrm{sub}}$
derived in Refs.~\cite{Rodini:2022wki,Liu:2024yee}\footnote{The factor of $2$ in the logarithm displayed here is absent from Eqs.~(60a) and (61a)--(61d) of Ref.~\cite{Liu:2024yee}. It follows from the normalization of the light-cone components and the exponential regulator parameter: those of Ref.~\cite{Liu:2024yee} differ from the corresponding quantities in Ref.~\cite{Luo:2019hmp} by $1/\sqrt2$.},
\begin{equation}
\begin{aligned}
 &\frac{\dd}{\dd\ln\mu^2}
 (\widetilde f_{F,R}^{\perp(1),\mathrm{sub}}
 -i\widetilde g_{F,R}^{\perp(1),\mathrm{sub}})(x_1,x_2,b_T)
\\
 =&\left[
 \frac{\alpha_sC_F}{2\pi}
 \ln\frac{\mu^2}{2[(x_1+x_2)p^+]^2}+\mathbb K_A\right]
 (\widetilde f_{F,R}^{\perp(1),\mathrm{sub}}
 -i\widetilde g_{F,R}^{\perp(1),\mathrm{sub}})(x_1,x_2,b_T)
 +O(\alpha_s^2).
\end{aligned}
 \label{eq:RG-sub}
\end{equation}
Here $\mathbb K_A$ is the one-loop evolution kernel acting on the momentum fractions at fixed $b_T$. Its explicit form and support regions are given in Ref.~\cite{Liu:2024yee}.

Combining the soft subtraction, coupling renormalization, and operator renormalization in Eqs.~\eqref{eq:S}, \eqref{eq:beta0-color-factors}, and \eqref{eq:RG-sub}, respectively, gives
\begin{align}
&(\widetilde f^{\perp(1)}_{F,R}-i\widetilde g^{\perp(1)}_{F,R})(x_1,x_2,b_T)\vert_{ O(\alpha_s^2) }\nonumber\\
=&(\widetilde f^{\perp(1)}_{F,B}-i\widetilde g^{\perp(1)}_{F,B})\vert_{ O(\alpha_s^2) }
-\frac{a_s}{2}s_1 (\widetilde f^{\perp(1)}_{F,R}-i\widetilde g^{\perp(1)}_{F,R})\vert_{ O(\alpha_s) }
-\frac{a_s\beta_0}{\epsilon}(\widetilde f^{\perp(1)}_{F,R}-i\widetilde g^{\perp(1)}_{F,R})\vert_{ O(\alpha_s) }
\nonumber\\
& - \left[\frac{2 a_s C_F}{\epsilon^2}+\frac{2 a_s C_F L_\zeta + \mathbb K_A}{\epsilon}\right]
 \otimes (\widetilde f^{\perp(1)}_{F,R}-i\widetilde g^{\perp(1)}_{F,R})\vert_{ O(\alpha_s) },
\label{eq:assembly}
\end{align}
with
\begin{equation}
 L_\zeta=\ln\frac{\mu^2}{2(x_3 p^+)^2}.
\end{equation}

Collecting terms of the same order in $\epsilon$ in
Eq.~\eqref{eq:assembly}, we obtain

\begin{equation}\label{eq:R-result}
(\widetilde f^{\perp(1)}_{F,R}-i\widetilde g^{\perp(1)}_{F,R})(x_1,x_2,b_T)\Big\vert_{ O(\alpha_s^2) }
=\mathcal N \sum_{j=-2}^{0}\epsilon^j
 (V_j+R_j+C_j)+O(\epsilon).
\end{equation}
Here $C_j$ collects the soft, coupling, and operator
counterterms. The individual terms are given in
Appendix~\ref{app:full-coefficients}.

\subsection{Pole cancellation and rapidity-regulator dependence}

For $0<t<1$ the coefficient of $1/\epsilon^2$ in the bare
correlator is $8C_F^2\delta(v)/(1-t)$. The soft counterterm
and the diagonal part of the operator counterterm each contribute
$-4C_F^2\delta(v)/(1-t)$. Their sum cancels the double pole.
Using the coefficients in Appendix~\ref{app:full-coefficients},
we can therefore write Eq.~\eqref{eq:R-result} as
\begin{equation}
(\widetilde f^{\perp(1)}_{F,R}-i\widetilde g^{\perp(1)}_{F,R})
(x_1,x_2,b_T)\Big\vert_{O(\alpha_s^2)}
=
\mathcal N
\left[
\frac{\mathcal R(v,t)}{\epsilon}
+\mathcal F(v,t)
\right]
+O(\epsilon),
\end{equation}
where $\mathcal R=W_{-1}$ and $\mathcal F=W_0$.
The remaining single-pole coefficient is
\begin{align}
\mathcal R(v,t)={}&
-\frac{2C_F^2}{1-t}(3+4\ln t)\delta(v)
-\frac{8C_F^2}{1-t}[1/v]_{+,t}
\nonumber\\
&+\frac{4C_F^2}{1-t}(2-v)
\theta(v)\theta(t-v)
\nonumber\\
&+\frac{2C_F}{1-t}
\frac{(v-1)[1+(1+t-v)^2]}{(v-t)^2}
\theta(v-1)\theta(1+t-v)
\nonumber\\
&-(N_c^2-1)(1-v)(1-v+v/N_c^2)
\theta(v)\theta(1-v)\delta(t).
\label{eq:pole}
\end{align}
For $0<t<1$, the first two lines describe the region $0\leq v\leq t$,
and the third line contributes for $1<v<1+t$. In the intervening
region $t<v<1$, the ordinary parts of $V_{-1}$ and $C_{-1}$
cancel. The term proportional to $\delta(t)$ survives and acts
on $f(v,0)$. The subtraction in Eq.~\eqref{eq:assembly} leaves
a single pole. Identifying its origin requires a comparison with
the corresponding collinear matrix elements. Accordingly,
$\mathcal F$ denotes the finite term of the partonic correlator
in this prescription.

The LO result and the VR coefficients are independent of
$\nu=1/\tau$. The explicit $\nu$ dependence resides in the RR
coefficients and the counterterms. Differentiating the expressions
in Appendix~\ref{app:full-coefficients} through $O(\epsilon^0)$
gives
\begin{align}
\frac{\partial}{\partial\ln\nu}
\sum_{j=-2}^0\epsilon^j R_j
&=
-\frac{8C_F^2}{1-t}
\left(\frac1\epsilon+2L_b-t\right)\delta(v),
\nonumber\\
\frac{\partial}{\partial\ln\nu}
\sum_{j=-2}^0\epsilon^j C_j
&=
+\frac{8C_F^2}{1-t}
\left(\frac1\epsilon+2L_b-t\right)\delta(v).
\end{align}
The two derivatives cancel, leaving the quark-target distribution
independent of the auxiliary regulator to this order,
\begin{equation}
\frac{\partial}{\partial\ln\nu}
(\widetilde f_{F,R}^{\perp(1)}
-i\widetilde g_{F,R}^{\perp(1)})
(x_1,x_2,b_T)
=0+O(\alpha_s^3).
\label{eq:nu-evolution}
\end{equation}
This cancellation through $O(\epsilon^0)$ is consistent with
Ref.~\cite{Liu:2024yee}.

\section{Conclusions}
\label{sec:conclusions}

We calculated the unpolarized quark--gluon--quark TMD correlator
for a massless quark target through $O(\alpha_s^2)$, retaining
both momentum fractions for $x_3=x_1+x_2>0$. The soft and
operator counterterms cancel the double pole of the bare
correlator. The logarithms of the auxiliary rapidity regulator
in the double-real contribution cancel those in the counterterms
through $O(\epsilon^0)$.

The single pole in Eq.~\eqref{eq:pole} shows why the result for
$0<x_3<1$ must be supplemented at the endpoint. For
$0<x_2<x_3<1$, the virtual--real single pole cancels against the
operator counterterm. A term proportional to $\delta(1-x_3)$
survives and contributes over $0<x_2<1$. The finite coefficient
also has a term supported at $x_3=1$.

The result is defined on smooth test functions with support away
from $x_3=0$. A comparison with the corresponding collinear
matrix elements is needed to determine the origin of the remaining
single pole and extract a finite small-$b_T$ matching coefficient.

\section{Acknowledgments}

This work is supported by the National Natural Science Foundation of China (Nos.~12565013) and the Jiangxi Provincial Natural Science Foundation (Grant No.~20242BAB20034).

\appendix

\section{Complete bare and renormalized distributional coefficients}\label{app:full-coefficients}

We list the VR coefficients $V_i$, the RR coefficients $R_i$,
and the counterterms $C_i$ in the normalization of
Eqs.~\eqref{eq:bare-result} and \eqref{eq:R-result}. Their sum
$W_i=V_i+R_i+C_i$ is a joint distribution in the variables
\begin{equation}
 t=1-x_3,\qquad v=t+x_2,\qquad x_3=1-t,\quad x_2=v-t,
 \qquad |\dd x_3\,\dd x_2|=|\dd t\,\dd v|.
\end{equation}
The regions $0<v<t$, $0\leq t<v<1$, and $1<v<1+t$
correspond to $x_2<0$, $0<x_2<x_3\leq1$, and $x_3<x_2<1$,
respectively.
All ordinary densities below vanish outside their stated intervals.

\subsection{Double and single poles}
The double-pole coefficients are
\begin{align}
 V_{-2}&=-\frac{2(N_c^2-1)}{x_3}\delta(v),&
 R_{-2}&=\frac{2(N_c^2-1)(2N_c^2-1)}{N_c^2x_3}\delta(v),&
 C_{-2}&=-\frac{8C_F^2}{x_3}\delta(v).
\end{align}

For the negative-$x_2$ sector (or $0<v<t$) the single poles are
\begin{align}
 V_{-1}={}&\frac{2(N_c^2-1)}{x_3}[1/v]_{+,t}
 -\frac{N_c^2-1}{x_3t}\left[2-\frac vt+t(1-v/t)^2\right]\nonumber\\
 &-\frac{N_c^2-1}{x_3}
 [4L_b-2t+(1-N_c^{-2})\ln x_3-i\pi]\delta(v),\\
 R_{-1}={}&-\frac{8C_F^2}{x_3}[1/v]_{+,t}
 +\frac{4C_F^2}{x_3}(2-v)\nonumber\\
 &+\frac{N_c^2-1}{6N_c^2x_3}
 [12(3N_c^2-1)L_b-12(N_c^2-1)L_{\rm rap}
 \nonumber\\ &+22N_c^2-4N_cn_f-12(2N_c^2-1)t]\delta(v).
\end{align}
The counterterm is specified explicitly by
\begin{align}
 C_{-1}={}&-\frac{N_c^2-1}{x_3}
 \left\{2[1/v]_{+,t}-\frac{2-v/t+t(1-v/t)^2}{t}
 +(5/2+\ln t)\delta(v)\right\}\nonumber\\
 &+\Bigg\{-\frac{4C_F^2}{x_3}[2(L_b-t)+L_\zeta-L_\nu]
 -\frac{2C_F\beta_0}{x_3}\nonumber\\ &-\frac{4C_F}{x_3}
 \left[\frac32C_F+(C_F-C_A/2)\ln x_3
 +\frac{C_A}{2}\ln\frac{x_3}{t}+\frac{i\pi C_A}{2}
 -\frac{5C_A}{4}\right]\Bigg\}\delta(v).
\end{align}

On $0\le t<v<1$, the single-pole coefficients including the contact at $t=0$ are
\begin{align}
 V_{-1}={}&\theta(t)\theta(v-t)
 \left[\frac{N_c^2-1}{x_3v}-\frac{4C_F^2(v-t)^2}{x_3^3}\right]\nonumber\\
 &-(N_c^2-1)(1-v)(1-v+v/N_c^2)\delta(t),\\
 R_{-1}={}&0,\\
 C_{-1}={}&-\theta(t)\theta(v-t)
 \left[\frac{N_c^2-1}{x_3v}-\frac{4C_F^2(v-t)^2}{x_3^3}\right].
\end{align}

For $1<v<1+t$ they are
\begin{equation}
 V_{-1}=\frac{2C_F(1+t-v)^2}{N_cx_3t^2},\qquad
 R_{-1}=\frac{2C_F(v-1)[1+(1+t-v)^2]}{x_3(v-t)^2},
 \qquad C_{-1}=-V_{-1}.
\end{equation}

\subsection{Finite coefficients for \texorpdfstring{$0<v<t$}{0<v<t}}

For $0<v<t$ we use $w=v/t$ and define
\begin{align}
 \mathcal P_{15}^{[v]}={}&(12L_b^2-12L_bt+\pi^2)\delta(v)\nonumber\\
 &+\bigl[-24L_b+12t+3w(8L_bt+6L_b-2t^2-5t)
 \nonumber\\ & +3w^2(-8L_bt^2-10L_bt-2L_b+4t^2+t+1)
 +3w^3(9L_bt^2+L_bt-t)\bigr][1/v]_{+,t}\nonumber\\
 &+\bigl[24-3w(8t+6) +3w^2(8t^2+10t+2)
 -3w^3(9t^2+t)\bigr][\ln(v/t)/v]_{+,t}.
\end{align}
Then
\begin{align}
 V_0={}&-\frac{N_c^2-1}{6x_3}\mathcal P_{15}^{[v]}
 +\frac{N_c^2-1}{2x_3t}\bigl\{L_b(4t-2)-t
 +[2L_b(1-t-4t^2)+1-t]w\nonumber\\
 &+[3L_b(3t^2-t)+t]w^2
  +[2-4t+2(4t^2+t-1)w+3(t-3t^2)w^2]\ln w\bigr\}
 \nonumber\\ & +\frac{N_c^2-1}{6N_c^2x_3}\mathcal P_{29}(t)\delta(v),\\
 R_0={}&-\frac{N_c^2-1}{N_c^2x_3}
 \bigg\{(N_c^2-1)(4L_b-2t)[1/v]_{+,t}
 -4N_c^2[\ln(v/t)/v]_{+,t}\nonumber\\
 &+h(t,v)+\left[\frac{\mathcal P_{27}(t)}{18}-H(t)\right]\delta(v)\bigg\},\\
 C_0={}&\frac{N_c^2-1}{x_3}(t-L_b)
 \left\{2[1/v]_{+,t}-\frac{2-v/t+t(1-v/t)^2}{t}
 +(5/2+\ln t)\delta(v)\right\}
 \nonumber\\ &-\frac{N_c^2-1}{12N_c^2x_3}\mathcal P_{18}(t)\delta(v).
\end{align}
Here the functions $h$ and $H$ are given by
\begin{align}
 h(t,v)&=\frac1v\left[\frac{\mathcal P_{23}(t,1-w)}{1-v}
 -(N_c^2-1)(4L_b-2t)+4N_c^2\ln w\right],\\
 H(t)&=\int_0^t\dd v\,h(t,v)\nonumber\\
 &=(N_c^2-1)t(t-4)L_b+\frac{N_c^2-1}{2}t^2
 +\left(\frac52-3N_c^2\right)t-N_c^2\left(\frac12+\frac{\pi^2}{6}\right) \nonumber\\
 &\quad +\left[\frac72-N_c^2+\left(\frac43N_c^2-2\right)t\right]\ln(1-t)
 +\frac12\ln^2 (1-t)+N_c^2\operatorname{Li}_2(t).
\end{align}
The functions $\mathcal P_i$ are given at the end of this appendix.

\subsection{Finite coefficients for \texorpdfstring{$0\leq t<v<1$}{t<v<1} and \texorpdfstring{$1<v<1+t$}{1<v<1+t}}

 For $t<v<1$, the ordinary VR density is
\begin{align}
 V_0^{\rm reg}(v,t)={}&-\frac{(N_c^2-1)^2}{N_c^2x_3^3}(v-t)(v-1)\mathcal P_4(t,v-t)
 \nonumber\\
 &+\frac{N_c^2-1}{2N_c^2x_3^2}
 \left[\frac{\mathcal P_7(t,v-t)}{t^2}+3(v-t)^2\right]\nonumber\\
 &+\frac{N_c^2-1}{4x_3^2t^2}\bigg\{
 \frac{\mathcal P_{20}(t,v-t)}{v}+t(v-1)(3v-t-2)\nonumber\\
 &-t^2(v-1)(9v-8t-1)
 \left[2L_b+\ln\frac{x_3t}{v(1-v)}\right]\nonumber\\
 &+(v-t)(4t-1)(3v-t-2)\ln\frac{v-t}{x_3v}\bigg\}.
\end{align}
At fixed $v$ the coefficient of $1/t$ in $V_0^{\rm reg}$ is
$g_0(v)=-(N_c^2-1)(1-v)(1-v+v/N_c^2)$. Subtracting this term
from the ordinary density and restoring it as a plus distribution,
we obtain the following result including the endpoint at $t=0$,
\begin{align}
 V_0={}&\theta(t)\theta(v-t)
 \left[V_0^{\rm reg}(v,t)-\frac{g_0(v)}{t}\right]
 +g_0(v)\left[\frac1t\right]_{+,v}\nonumber\\
 &-(N_c^2-1)(1-v+v/N_c^2)
 \left[1+(1-v)\{2L_b-\ln(1-v)\}\right]\delta(t),\\
 R_0={}&0,\\
 C_0={}&\theta(t)\theta(v-t)\frac{N_c^2-1}{x_3}(t-L_b)
 \left[\frac1v-\left(1-\frac1{N_c^2}\right)\frac{(v-t)^2}{x_3^2}\right].
\end{align}
The square bracket in the ordinary term is integrated as a unit.
At fixed $v$ the plus prescription is
\[
 \int_0^v\dd t\, [1/t]_{+,v} f(v,t)
 =\int_0^v\dd t\,\frac{f(v,t)-f(v,0)}{t}.
\]

For $1<v<1+t$ we use $y=(v-1)/t$ and $w=1-y=(1+t-v)/t$.
The finite coefficients are
\begin{align}
 V_0={}&\frac{N_c^2-1}{N_c^2x_3t}
 [2L_btw^2-t^2w-2tw^2\ln w-tw^2+tw+w-1],\\
 R_0={}&\frac{N_c^2-1}{N_c^2x_3}
 \frac{\mathcal P_{25}(t,y)}{(v-t)^2},\\
 C_0={}&\frac{N_c^2-1}{N_c^2x_3}(t-L_b)w^2.
\end{align}
There are no additional contacts on $v=t$ or $v=1$.

\subsection{Explicit functions entering the finite coefficients}
The distribution $\mathcal P_{15}^{[v]}$ was defined above
for $0<v<t$. We list the remaining functions $\mathcal P_i$
according to the support of the terms they multiply.

\paragraph{Terms multiplying $\delta(v)$.}
The counterterm, real and virtual contributions involve, respectively,
$\mathcal P_{18}$, $\mathcal P_{27}$ and $\mathcal P_{29}$.
\begin{align}
\mathcal P_{18}(t)&=-18 L_b+24 L_\nu L_b-6 L_b^2-12 L_b L_\zeta+32 L_b N_c^2-24 L_\nu L_b N_c^2 \nonumber\\
&\quad+6 L_b^2 N_c^2+12 L_b L_\zeta N_c^2-8 L_b N_c n_f+12 i \pi  L_b N_c^2-\pi ^2\nonumber\\
&\quad+\pi ^2 N_c^2+18 t-12 L_\nu t+24 L_b t+12 L_\zeta t-32 N_c^2 t+12 L_\nu N_c^2 t\nonumber\\
&\quad-24 L_b N_c^2 t-12 L_\zeta N_c^2 t+8 N_c n_f t-12 i \pi  N_c^2 t-12 L_b \log (1-t)\nonumber\\
&\quad+12 t \log (1-t)+12 L_b N_c^2 \log \left(\frac{1-t}{t}\right)\nonumber\\
&\quad-12 N_c^2 t \log \left(\frac{1-t}{t}\right).
\end{align}
\begin{align}
\mathcal P_{27}(t)&=-72 L_b L_{\rm rap}-143 N_c^2-132 L_b N_c^2-72 L_b^2 N_c^2+72 L_b L_{\rm rap} N_c^2\nonumber\\
&\quad+20 N_c n_f+24 L_b N_c n_f-6 \pi ^2+36 t+36 L_b t+36 L_{\rm rap} t+3 N_c^2 t\nonumber\\
&\quad+36 L_b N_c^2 t-36 L_{\rm rap} N_c^2 t-12 N_c n_f t-9 t^2-18 L_b t^2+9 N_c^2 t^2\nonumber\\
&\quad+18 L_b N_c^2 t^2+36 \log (1-t)-57 N_c^2 \log (1-t)+12 N_c n_f \log (1-t)\nonumber\\
&\quad-36 t \log (1-t)+24 N_c^2 t \log (1-t)-9 N_c^2 \log ^2(1-t)+36 \log (1-t) \log (t)\nonumber\\
&\quad+18 N_c^2 \log (1-t) \log (t)+36 \text{Li}_2(1-t)+18 N_c^2 \text{Li}_2(1-t).
\end{align}
\begin{align}
\mathcal P_{29}(t)&=-12 L_b^2 N_c^2+12 i \pi  L_b N_c^2+\pi ^2 N_c^2+12 L_b N_c^2 t-6 i \pi  N_c^2 t\nonumber\\
&\quad+12 L_b \log (1-t)-12 L_b N_c^2 \log (1-t)-6 t \log (1-t)+6 N_c^2 t \log (1-t)\nonumber\\
&\quad+6 \log (1-t) \log (t)-6 N_c^2 \log (1-t) \log (t)-6 \text{Li}_2(t)\nonumber\\
&\quad-6 N_c^2 \text{Li}_2(t).
\end{align}

\paragraph{Real density on $0<v<t$.}
In this formula only, set
\[
 y=1-v/t,\qquad w=v/t,\qquad q=1-v .
\]
We have
\begin{align}
\mathcal P_{23}(t,y)
={}&(N_c^2-1)\bigg[2L_b(q^3+q)
 +t\bigl(2t^2w^3-t^2w^2-3tw^2+2tw+2w-2\bigr)
 +q^3\ln\frac{x_3}{q}\bigg]\nonumber\\
&+N_c^2y^2q^2\ln\frac{y}{x_3}
 -q\bigl[N_c^2(q^2+qy^2+2)+twq\bigr]\ln w
 +q^2\ln(1-ty).
\end{align}

\paragraph{Virtual density on $t<v<1$.}
In the following three formulas $x_2=v-t$, so that $t+x_2=v$
and $1-t-x_2=1-v$.
\begin{align}
\mathcal P_{4}(t,x_2)&=-2+2 L_b+\log (t)-\log \left(\frac{x_2 \left(1-\frac{x_2}{1-t}\right)}{1-t}\right).
\end{align}
\begin{align}
\mathcal P_7(t,x_2)
={}&t^2x_2(4L_b-2t-3x_2)
 +2t^2x_2\ln\frac{(1-t)t}{x_2(1-x_2)}\nonumber\\
&-2(t+x_2-1)(tx_2-x_2+1)
 \ln\left(1-\frac{tx_2}{(1-t)(1-x_2)}\right).
\end{align}
\begin{align}
\mathcal P_{20}(t,x_2)
={}&t(t+x_2-1)\bigl[2L_bt(t^2+10tx_2-t+9x_2^2-5x_2-4)\nonumber\\
&+4t^3+8t^2x_2-2t^2-9tx_2+2t-3x_2^2+2x_2\bigr]\nonumber\\
&+t^2(t+x_2-1)(t^2+10tx_2-t+9x_2^2-5x_2-4)
 \ln\frac{(1-t)t}{(t+x_2)(1-t-x_2)}\nonumber\\
&-x_2(4t^3+12t^2x_2-10t^2+8tx_2^2-5tx_2+2t+x_2^2-2x_2)
 \ln\frac{x_2}{(1-t)(t+x_2)}.
\end{align}

\paragraph{Real density on $1<v<1+t$.}
The arguments for this interval are
\[
 y=(v-1)/t,\qquad w=(1+t-v)/t,\qquad q=v-t .
\]
We have
\begin{align}
\mathcal P_{25}(t,y)
={}&2N_c L_bty(1+t^2w^2)
 +N_c(t^3w^3-3t^2w^2+4t^2w-tw-1)\nonumber\\
&-\bigl[q^2+N_cty(1+tw)^2\bigr]\ln q
 +y\bigl[2N_ct^2w+(1+w)q^2\bigr]\ln y\nonumber\\
&+\bigl[w^2q^2-N_cty(1+t^2w^2)\bigr]\ln w
 +\bigl[w^2q^2+N_cty(1+t^2w^2)\bigr]\ln x_3 .
\end{align}

\input{paper.bbl}
\end{document}

%% file: paper.bbl
\providecommand{\href}[2]{#2}\begingroup\raggedright\endgroup